\documentclass{article}

\usepackage{arxiv}
\usepackage[utf8]{inputenc}
\usepackage[T1]{fontenc}
\usepackage{hyperref}
\usepackage{url}
\usepackage{booktabs}
\usepackage{amsfonts}
\usepackage{amsmath}
\usepackage{amsthm}
\usepackage{graphicx}
\usepackage{xcolor}
\usepackage{siunitx}

\newtheorem{proposition}{Proposition}
\newcommand{\Cov}{\operatorname{Cov}}
\newcommand{\Var}{\operatorname{Var}}
\newcommand{\est}[1]{\hat{#1}}

\title{HyperBall on the GPU, with Most of Its Error Removed}

\author{
  Alex Hodge \\
  Independent Researcher, London, UK \\
  \texttt{alex.hodge@gmail.com}
}

\begin{document}
\maketitle

\begin{abstract}
HyperBall estimates the closeness and harmonic centrality of every node of a
large graph by passing HyperLogLog counters along its edges.
We make it faster and more accurate.
First, we show that the errors of the counts at successive steps are not
independent noise: for one node, they form a random walk whose clock is the
square of the ball's size.
In an undirected graph that walk is known at two points, because a node's degree
and the size of its component are both known exactly.
Interpolating between them gives a correction with a closed form, which costs two
more sums per node and no further passes over the graph.
On five large web, citation and social graphs it cuts the average error by a factor
of 5 to 11, so that counters of 64 bytes are more accurate than ordinary ones of
\num{1024}.
We extend the correction to directed graphs, and on Common Crawl's graph of
\num{126} million web domains it cuts the average error of harmonic centrality from
\SI{0.87}{\percent} to \SI{0.053}{\percent}, averaging \num{256} runs of \num{64}
registers.
Second, we describe a GPU implementation for general graphs, which shares out
hubs between threads and skips nodes whose neighbours have not changed.
With \num{256} or \num{1024} registers a laptop GPU is 12 to 21 times faster on
those five graphs than WebGraph, the reference implementation, on the same laptop's 20
threads.
\end{abstract}


\section{Introduction}

How close a node is to all the others is one of the oldest measures of its
importance.
Closeness centrality is the reciprocal of a node's total distance to the rest;
harmonic centrality adds up the reciprocals of the distances, which also makes
sense when some nodes cannot be reached~\cite{boldi2014axioms}.
Computing either exactly takes a search from every node, which is out of reach
for graphs with millions of them.

HyperBall~\cite{boldi2013hyperball} avoids the searches.
Each node keeps a HyperLogLog counter~\cite{flajolet2007hyperloglog} of the
nodes within $t$ steps of it, its \emph{ball} of radius $t$.
Joining the counters of a node's neighbours to its own gives the ball of radius
$t+1$, so a run takes only as many passes over the edges as the graph has steps
across.
How much a count grows from one step to the next is the number of nodes at that
distance, and every distance-based centrality follows from those numbers.
Its predecessor, HyperANF~\cite{boldi2011hyperanf}, was used to measure the
degrees of separation of the Facebook graph~\cite{backstrom2012four}.

Two things limit it.
One is accuracy.
With $m$ registers a counter has a relative standard error of about
$1.04/\sqrt{m}$, or \SI{3.2}{\percent} for \num{1024} registers, and halving it
takes four times the memory and time.
HyperBall's authors note the difficulty of proving a bound for the centralities
themselves, and suggest estimating the error from repeated runs.
The other is speed: each pass reads a whole counter for every edge, in no
particular order, so it is bound by memory bandwidth.

This paper addresses both.
\begin{itemize}
  \item \textbf{A model of the error} (Section~\ref{sec:error}).
    We show that for any counter that can be merged, HyperLogLog's included, the errors
    in a node's successive counts, if estimated as well as possible, have the covariance
    of a Brownian motion whose time, for large balls, is the square of the ball's size.
    HyperLogLog's usual estimates follow it closely.
  \item \textbf{A correction} (Section~\ref{sec:correction}).
    The error is known exactly after the first step, where the ball is the node
    and its neighbours, and at the end, where it is the whole component.
    The best linear prediction between the two gives a closed-form correction.
    It needs one run, and no more memory for counters.
    It also improves, and combines with, estimators that use a sketch's
    history~\cite{cohen2015ads}.
  \item \textbf{The same for directed graphs} (Section~\ref{sec:directed}).
    Two searches give most of what the correction needs there, and a second run the rest.
    We test it on Common Crawl's graph of \num{126} million web domains.
  \item \textbf{A GPU implementation for general graphs}
    (Section~\ref{sec:gpu}), whose results match a CPU reference.
\end{itemize}

We previously ran HyperBall on a GPU for one kind of graph, the visibility graphs
of urban analysis~\cite{hodge2026vga}, which are dense and have few steps.
We know of no other GPU implementation of HyperBall or HyperANF, and found none
among the 418 papers that OpenAlex lists as citing them or the related methods of
Section~\ref{sec:related}.
The implementation here is new, and handles sparse, irregular and high-diameter
graphs.
Using a known total to improve a sketch's estimates is not new
(Section~\ref{sec:related}).
Nor is the statistics behind the error model, but to our knowledge its use for sketches
is, and so is the closed-form correction that follows from it, which fixes the error at
both ends and works on HyperBall's ordinary counters.

\section{Background}
\label{sec:background}

\paragraph{HyperLogLog.}
A counter has $m = 2^p$ registers.
To count an item, it is hashed; $p$ bits of the hash choose a register, and the
position of the first 1 in the rest is a \emph{rank}.
The register keeps the largest rank it has seen.
The number of distinct items is estimated from the harmonic mean of $2^{r}$ over
the registers $r$, with corrections for small
counts~\cite{flajolet2007hyperloglog,heule2013hyperloglog}.
The counter of a union is the larger of each pair of registers.

\paragraph{HyperBall.}
Let $c_t(v)$ be the size of the ball of radius $t$ around $v$, itself included,
and $\est{c}_t(v)$ its estimate.
HyperBall accumulates
\begin{equation}
  \label{eq:sums}
  \sum_{t \ge 1} f(t)\,\bigl(\est{c}_t(v) - \est{c}_{t-1}(v)\bigr),
\end{equation}
where $f(t) = t$ gives the total distance, and so closeness, and $f(t) = 1/t$
gives harmonic centrality.
It stops when no counter changes.
All nodes use the same hash function, as they must for a union to count each node
once.

\section{How the errors are related}
\label{sec:error}

Fix a node, and let its balls be $B_1 \subset B_2 \subset \dots \subset B_T$, with
sizes $c_1 < c_2 < \dots < c_T$.
Their counts all use the same hash, and most of what is in one ball is in the
next.
So a hash that happens to make one count too high tends to make the next too high
as well.

We make that precise for any counter whose registers can be merged.
Let $X_A$ be a register that has counted a set $A$.
Take the number of items it has seen to be Poisson, as is usual in analysing
HyperLogLog~\cite{flajolet2007hyperloglog}, with a mean proportional to the size $a$
of $A$, and let $p_a$ be the distribution of $X_A$.
All that we ask is that \emph{counts add}: merging it with the register of a separate
set of size $c$ gives one distributed as $p_{a+c}$.
That holds for HyperLogLog, whose registers merge by taking the larger.
Write $S_a(x) = \partial_a \log p_a(x)$ for the score of $a$, and $I(a) = \Var(S_a(X_A))$
for the Fisher information about $a$.

\begin{proposition}
\label{prop:cov}
Let $A \subset B$ have sizes $a < b$. Then $\mathrm{E}[S_a(X_A) \mid X_B] = S_b(X_B)$.
So if $e_A = S_a(X_A)/I(a)$, and $\est{b}$ is any estimate of $b$ from $X_B$ whose mean
grows at rate 1 with $b$,
\begin{equation}
  \label{eq:law}
  \Cov(e_A, \est{b}) = \Var(e_A) = 1/I(a).
\end{equation}
\end{proposition}

\begin{proof}
$X_B$ merges $X_A$ with the register $Z$ of $B \setminus A$, which is independent of it
and has distribution $p_{b-a}$.
Hold that fixed and vary the distribution of $X_A$.
For any function $g$, writing $\ast$ for merging,
\[
  \mathrm{E}[S_a(X_A)\,g(X_B)]
  = \sum_{x,z} \partial_a p_a(x)\, p_{b-a}(z)\, g(x \ast z)
  = \frac{d}{db} \sum_{y} p_b(y)\, g(y)
  = \mathrm{E}[S_b(X_B)\,g(X_B)],
\]
where the second step uses that counts add.
(A register takes finitely many values, so the sums can be differentiated.)
As $g$ is arbitrary, that is the first claim.
With $g = \est{b}$ the derivative is 1, and dividing by $I(a)$ gives the second.
\end{proof}

With $m$ registers, scores and information add up: from here $S_a$ and $I(a)$ are those of
all of them.
Then $e_A$ is to first order the error of the best estimate of $a$, that of maximum likelihood.
So~\eqref{eq:law} says that what the errors of the two counts share is the whole variance
of the smaller one's.
Neither fact behind this is new to statistics.
The first claim is the data processing theorem for
scores~\cite[Proposition~4]{rioul2011information}, and the second says that an efficient
estimate is uncorrelated with its difference from any
other~\cite[Lemma~2.1]{hausman1976specification}.
Gratton and Challinor~\cite{gratton2020understanding} derive the same relation for
models fitted to nested sets of data.
We have not found it applied to sketches.

For a chain of sets it follows that the products $I(c_t)\,e_t$ are a martingale, read from
the largest set to the smallest, and that $\Cov(e_t, e_u) = 1/I(c_t)$ for $t < u$.
That is the covariance of a Brownian motion $W$ at the times $1/I(c_t)$.
When sets are large, a register's distribution depends on their size only through its
scale, but for a small ripple from the rounding of ranks.
Then $1/I(c) = s^2 c^2$, with $s$ the relative standard error of a count.
So $e_t$ has the covariance of $W(s^2 c_t^2)$: the clock is the square of the ball's size.
Appendix~\ref{sec:clock} gives the clock for sets of any size.

\paragraph{An idealised counter.}
The simplest example keeps, in each register, the smallest of independent
$\mathrm{Exp}(1)$ values given to the items counted.
A union is the smaller of each pair, and a register that has counted $a$ items is
distributed as $\mathrm{Exp}(a)$, so $I(a) = m/a^2$ exactly.
HyperLogLog's ranks are, but for its sharing of items between registers, the
rounded logarithms of such values~\cite{cohen2015ads}.

\paragraph{HyperLogLog's own estimate.}
HyperLogLog does not use maximum likelihood.
But for large sets its standard error is
$1.039/\sqrt{m}$~\cite{flajolet2007hyperloglog}, and the least possible, from the Fisher
information in its registers, is $1.037/\sqrt{m}$.
It is close enough to the best for the law to describe it well, as we check below.

\paragraph{What follows.}
\emph{The error of a centrality does not average out over the steps.}
Most of a node's distance is to nodes reached while its ball is a large part of
the graph, when its error is nearly that of the last count.

\emph{Nor does it average out over the nodes.}
The last count is of the same set for every node in a component, with the same
hash, so it has the same error for all of them.
A run's centralities are therefore mostly too high together, or too low
together.
That is why HyperBall ranks nodes much better than it measures them.

\begin{figure}[t]
  \centering
  \includegraphics[width=0.92\columnwidth]{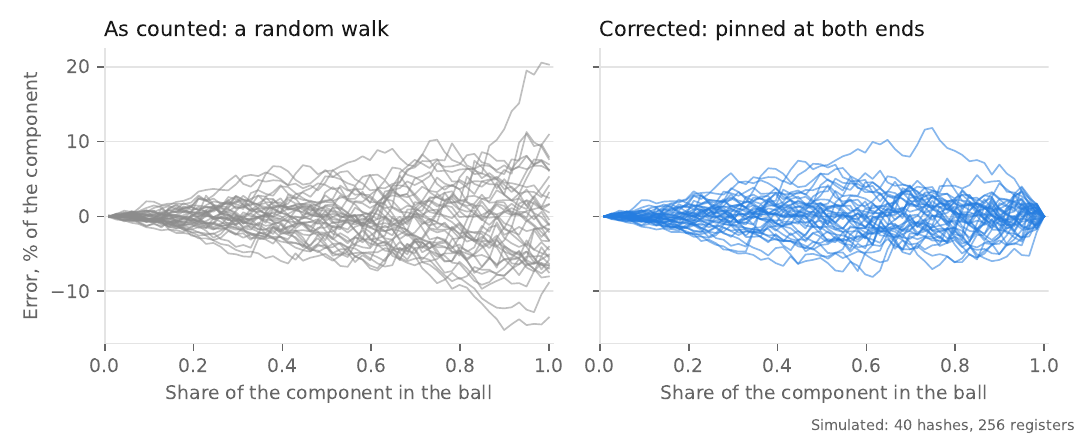}
  \caption{The error of a node's count as its ball grows, for 40 hashes: as
  counted, and after the correction of Section~\ref{sec:correction}.
  Simulated, with 256 registers.}
  \label{fig:walks}
\end{figure}

\paragraph{Does HyperLogLog follow the model?}
Figure~\ref{fig:walks} (left) shows its errors, which spread as the ball grows.
We counted eight nested sets, of \num{1000} to a million items, with \num{20000}
random hashes at $p = 10$.
For the seven sets of \num{10000} items or more, those counts are not affected
by the switch to linear counting.
Where the prediction for $\Cov(\est{a}, \est{b})/(a^2 s^2)$ is 1, we found 0.89 to
1.03 for sets of at least \num{50000}.
Smaller sets inside much larger ones have too little covariance to measure this
way.

\section{Correcting them}
\label{sec:correction}

In an undirected graph two of the counts need not be estimated.
The first is $c_1 = 1 + k$, where $k$ is the node's degree.
The last is $c_T = n$, the size of its component, which one search or union-find
pass gives for every node.
So the errors $e_1 = \est{c}_1 - c_1$ and $e_T = \est{c}_T - n$ are known.
Given those, the expected error of a Brownian motion in between is on the straight
line, in its own time, that joins them: it is a Brownian bridge.
We subtract it (Figure~\ref{fig:walks}, right):
\begin{equation}
  \label{eq:bridge}
  c^*_t = \est{c}_t - e_1
    - \frac{\est{c}_t^{\,2} - \est{c}_1^{\,2}}{\est{c}_T^{\,2} - \est{c}_1^{\,2}}\,(e_T - e_1).
\end{equation}
The true sizes that set the clock are unknown, so we use the estimates, which
also makes $c^*_1$ and $c^*_T$ exact.
Under the model this is the best linear unbiased correction of the counts.
(Section~\ref{sec:history} uses more than the counts.)
Using the known error of one estimate to improve another is the method of control
variates, which has been applied to sketches that count
frequencies~\cite{pratap2021variance}.
It leaves a variance of
\begin{equation}
  \label{eq:left}
  \Var(c^*_t) = s^2\,\frac{(c_t^2 - c_1^2)(n^2 - c_t^2)}{n^2 - c_1^2}
  \;\approx\; s^2 c_t^2 \left(1 - \frac{c_t^2}{n^2}\right)
  \quad\text{for } c_1 \ll c_t .
\end{equation}

The correction is linear in $\est{c}_t$ and $\est{c}_t^{\,2}$, so the counts
themselves need not be kept.
It is enough to accumulate, for $t \ge 2$,
\begin{equation}
  S = \sum_t f(t)(\est{c}_t - \est{c}_{t-1}), \qquad
  S' = \sum_t f(t)(\est{c}_t^{\,2} - \est{c}_{t-1}^{\,2}),
\end{equation}
and at the end the corrected sum is
\begin{equation}
  \label{eq:corrected}
  f(1)\,k + S - \frac{e_T - e_1}{\est{c}_T^{\,2} - \est{c}_1^{\,2}}\,S' .
\end{equation}

\paragraph{Why not simply rescale?}
A more obvious remedy is to multiply every count by $n/\est{c}_T$, so that the
last is right.
Under the model, the variance that leaves is
$2 s^2 c_t^2 (1 - c_t/n)$ to first order.
Compared with~\eqref{eq:left} that is larger by a factor of $2/(1 + c_t/n)$.
For balls that cover most of the component the two are close.
For balls below half of it, rescaling is worse than leaving the counts alone,
because it adds the error of a count that has little to do with them; for small
balls it doubles the variance.
Under the same model, the correction in~\eqref{eq:bridge} is never worse than the
plain counts.

\paragraph{When each end matters.}
In most large networks the first step reaches a tiny part of the graph, and
nearly all of the gain comes from the far end.
The near end matters where nodes see much of the graph at once, as in the
visibility graphs of~\cite{hodge2026vga}.
In our software for those~\cite{hodge2026enfilade}, correcting at that end alone
cut the average error in a closeness-based measure from about \SI{15}{\percent}
to \SI{6}{\percent} on 20 plans.

\paragraph{Limits.}
The far end needs the size of the set each node can reach.
For undirected graphs, and within a strongly connected component, that is easy.
For general directed graphs it is as hard as the problem HyperBall solves, but
Section~\ref{sec:directed} shows a way round that for most nodes of graphs like the web.

\section{Directed graphs}
\label{sec:directed}

On the web what matters is who links to a site, so its centrality adds up the
distances \emph{to} it, from the nodes that can reach it.
HyperBall does that by joining to a node's counter those of the nodes that link to it.
The first step is still known, from the number of links in.
The last is not: every node may be reached from a different set.

\paragraph{Most of the last count is known.}
Take any node $h$, and let $R$ be the set of nodes that reach it, itself included.
If $h$ reaches a node $v$, then all of $R$ reaches $v$ too.
So the set that reaches $v$ is $R$ and some \emph{strays}, which reach $v$ but not $h$.
One search from $h$ against the links gives $|R|$, and one along them gives the nodes
$v$ to which this applies.
We take for $h$ the node with the largest product of links in and links out, which on the
web is all but certain to be in the largest strongly connected component, the \emph{core}.

The strays are counted by a second run of HyperBall, in which only the nodes outside $R$
start with themselves in their counter.
A count's error is in proportion to its size, and there are usually few strays, so this
adds little.
The last count is then taken to be $|R|$ plus the number of strays, and the
correction~\eqref{eq:corrected} applies as before.
For nodes that $h$ does not reach, only the first step is corrected.

\paragraph{Averaging runs.}
A graph this large may leave room only for small counters.
Boldi and Vigna~\cite{boldi2013hyperball} suggest repeating runs to improve the estimates.
The average of $k$ runs with $m$ registers is about as accurate as one with $km$, in the
memory of one.
But it exposes a small bias.
In~\eqref{eq:bridge} the clock is read from the counts, whose errors are related to
the one being removed.
For a ball with a share $x = c_t/n$ of the final count, that leaves on average, to second
order,
\begin{equation}
  \label{eq:bias}
  \mathrm{E}[c^*_t] - c_t \approx 2 s^2 x (1 - x)\, c_t .
\end{equation}
It is far below the error of one run, but averaging does not reduce it.
We subtract it, which takes one more sum for each measure, of $f(t)$ times the growth in
$\est{c}_t^{\,3}$.

\section{Implementation}
\label{sec:gpu}

The graph is stored as adjacency arrays in GPU memory, along with two sets of
counters, for the current step and the next.
Registers take a byte each.
Eight are joined at a time in a 64-bit word, by a byte-wise maximum made of
ordinary integer operations, as HyperANF does with narrower
registers~\cite{boldi2011hyperanf}.

\paragraph{Sharing out the work.}
A warp of 32 threads works on one node.
Each thread has $m/256$ words of the counter, or one word for some of the threads
when $m < 256$, and the kernel is compiled separately for each such number so
that they stay in registers.
Degrees vary by orders of magnitude, so nodes are not assigned in advance: a warp
takes the next few from a shared position in the list when it has finished.
Nodes with more than \num{2048} neighbours are hubs.
Their neighbour lists are cut into chunks, which any warp can take, and a second
pass joins the results.

\paragraph{Joining and counting in one pass.}
Once a warp has joined a node's neighbours it has the new counter in registers.
It compares it with the old one, and only if they differ estimates the count and
updates the node's sums.
The harmonic sum is accumulated in fixed point, so its value does not depend on
the order of the additions.
The results match a simple CPU implementation to within \num{1e-9}: on random
graphs, paths and graphs with hubs, at five precisions, with and without the
skipping described next, and on web-Google at $p = 8$.

\paragraph{Skipping what has not changed.}
Late in a run most counters are full.
A neighbour whose counter did not change in the last step has nothing to add, as
the node already joined it.
We keep a bit per node for this, and test 32 neighbours at once before reading any
counters.
When the nodes that changed have less than a quarter of the edges between them,
we also list the nodes next to them, and visit only those.
This is the purpose of the systolic computation in
HyperBall~\cite{boldi2013hyperball}.

\paragraph{Memory.}
Counters take $2^{p+1}$ bytes a node.
A GPU with \SI{16}{\giga\byte} has room for about \num{30} million nodes at
$p = 8$, or \num{7} million at $p = 10$, less what the graph needs.

\section{Evaluation}
\label{sec:evaluation}

\begin{table}[t]
  \centering
  \caption{Graphs, from the SNAP collection~\cite{snap}, taken as undirected.
  Steps are those needed at $p = 8$, including the last, which finds nothing new.}
  \label{tab:graphs}
  \small
  \begin{tabular}{@{}lrrrrr@{}}
    \toprule
    Graph & Nodes & Edges & Largest component & Largest degree & Steps \\
    \midrule
    web-Google & \num{875713} & \num{4322051} & \num{855802} & \num{6332} & 20 \\
    cit-Patents & \num{3774768} & \num{16518947} & \num{3764117} & \num{793} & 21 \\
    wiki-topcats & \num{1791489} & \num{25444207} & \num{1791489} & \num{238342} & 9 \\
    LiveJournal & \num{4847571} & \num{42851237} & \num{4843953} & \num{20333} & 17 \\
    Orkut & \num{3072441} & \num{117185083} & \num{3072441} & \num{33313} & 9 \\
    roadNet-CA & \num{1965206} & \num{2766607} & \num{1957027} & \num{12} & 854 \\
    \bottomrule
  \end{tabular}
\end{table}

We use six graphs (Table~\ref{tab:graphs}): two web graphs, two social networks, a
citation network, and a road network, whose diameter is far larger.
Edge directions are ignored.
Everything runs on one laptop, with an Intel i7-12700H (20 threads),
\SI{32}{\giga\byte} of memory, and an NVIDIA RTX 3080 Ti Laptop GPU with
\SI{16}{\giga\byte}.

\subsection{Accuracy}

\begin{figure}[t]
  \centering
  \includegraphics[width=0.62\columnwidth]{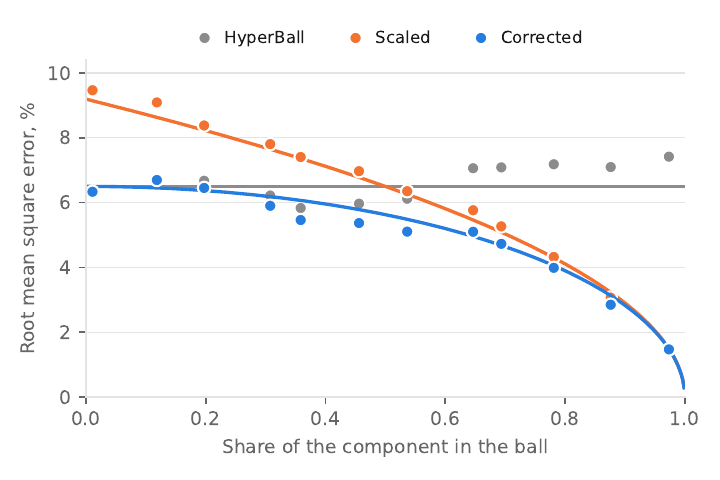}
  \caption{Error in the size of a node's ball in web-Google, by how much of the
  component the ball covers: 300 nodes, 60 hashes, $p = 8$.
  Dots are measured; lines are what Section~\ref{sec:correction} predicts, with
  nothing fitted.}
  \label{fig:balls}
\end{figure}

\paragraph{Ball sizes.}
Figure~\ref{fig:balls} tests the model on a real graph.
For 300 random nodes of web-Google, we compared the size of every ball with the
exact one, over 60 different hashes.
The errors of all three estimates follow the predicted curves.
As predicted, scaling makes small balls worse, by about half
for the smallest, and the correction does not.

\begin{table}[t]
  \centering
  \caption{Average relative error (\si{\percent}) for 500 random nodes of the
  largest component, against exact searches.
  \emph{Plain} is HyperBall; \emph{scaled} makes the last count right;
  \emph{ours} is the corrected estimate, Equation~\eqref{eq:corrected}.
  Averages are over 100 hashes (20 for roadNet-CA); the best is in bold.}
  \label{tab:accuracy}
  \small
  \begin{tabular}{@{}lrrrrrrr@{}}
    \toprule
    & & \multicolumn{3}{c}{Harmonic centrality} & \multicolumn{3}{c}{Total distance} \\
    \cmidrule(lr){3-5}\cmidrule(l){6-8}
    Graph & $p$ & Plain & Scaled & Ours & Plain & Scaled & Ours \\
    \midrule
    web-Google & 6 & 8.45 & 1.84 & \textbf{1.49} & 10.66 & 2.23 & \textbf{1.88} \\
     & 8 & 5.09 & 0.98 & \textbf{0.75} & 6.35 & 1.16 & \textbf{0.96} \\
     & 10 & 1.96 & 0.49 & \textbf{0.40} & 2.57 & 0.59 & \textbf{0.52} \\
    \addlinespace
    cit-Patents & 6 & 9.22 & 1.20 & \textbf{0.97} & 10.73 & 1.33 & \textbf{1.12} \\
     & 8 & 3.93 & 0.57 & \textbf{0.48} & 4.53 & 0.63 & \textbf{0.55} \\
     & 10 & 2.64 & 0.32 & \textbf{0.24} & 3.07 & 0.35 & \textbf{0.28} \\
    \addlinespace
    wiki-topcats & 6 & 8.90 & 1.39 & \textbf{1.24} & 10.09 & 1.51 & \textbf{1.40} \\
     & 8 & 4.75 & 0.70 & \textbf{0.61} & 5.46 & 0.75 & \textbf{0.68} \\
     & 10 & 2.27 & 0.38 & \textbf{0.32} & 2.70 & 0.41 & \textbf{0.36} \\
    \addlinespace
    LiveJournal & 6 & 10.29 & 1.54 & \textbf{1.21} & 12.20 & 1.70 & \textbf{1.40} \\
     & 8 & 4.02 & 0.69 & \textbf{0.58} & 4.77 & 0.78 & \textbf{0.69} \\
     & 10 & 2.59 & 0.33 & \textbf{0.30} & 2.93 & 0.38 & \textbf{0.35} \\
    \addlinespace
    Orkut & 6 & 9.04 & 1.65 & \textbf{1.37} & 10.87 & 1.76 & \textbf{1.52} \\
     & 8 & 4.18 & 0.79 & \textbf{0.69} & 4.93 & 0.84 & \textbf{0.76} \\
     & 10 & 2.51 & 0.38 & \textbf{0.31} & 2.99 & 0.41 & \textbf{0.35} \\
    \addlinespace
    roadNet-CA & 6 & 6.33 & 4.03 & \textbf{3.06} & 10.58 & 4.33 & \textbf{3.72} \\
     & 8 & 3.91 & 2.69 & \textbf{1.62} & 8.09 & 2.83 & \textbf{2.19} \\
     & 10 & 1.78 & 1.12 & \textbf{0.70} & 3.55 & 1.17 & \textbf{0.90} \\
    \bottomrule
  \end{tabular}
\end{table}

\paragraph{Centralities.}
Table~\ref{tab:accuracy} compares harmonic centralities and total distances with
exact ones.
On the five graphs with small diameters, the correction cuts the error by a factor
of 5 to 11.
On the road network, where a node's distances are spread over hundreds of steps
and less of the total is settled near the end, it cuts it by a factor of 2 to 4.
It is better than scaling in all 36 cases, by about \SI{17}{\percent} on average.

The same accuracy can be had with much smaller counters.
On five of the six graphs, corrected harmonic centralities from 64 registers are
more accurate than plain ones from \num{1024}, for a sixteenth of the memory.

\paragraph{One error, shared.}
Plain errors are almost entirely common to all nodes, as Section~\ref{sec:error}
predicts: in four runs out of five, all 500 sampled nodes were off in the same
direction.
That is also why the correction does not change how nodes are ranked.
Spearman's correlation with the exact harmonic centralities is 0.998 or more at
$p = 10$ with and without it, and they differ by less than 0.002 everywhere.
The correction is for uses that need the values: comparing nodes of different
graphs, or of one graph over time, or reporting distances.

\subsection{Directed graphs}

\begin{table}[t]
  \centering
  \caption{Average relative error (\si{\percent}) on directed graphs, for 500 random
  nodes of those that the core reaches, against exact searches, over 100 hashes.
  Columns are as in Table~\ref{tab:accuracy}.}
  \label{tab:directed}
  \small
  \begin{tabular}{@{}lrrrrrrr@{}}
    \toprule
    & & \multicolumn{3}{c}{Harmonic centrality} & \multicolumn{3}{c}{Total distance} \\
    \cmidrule(lr){3-5}\cmidrule(l){6-8}
    Graph & $p$ & Plain & Scaled & Ours & Plain & Scaled & Ours \\
    \midrule
    web-Google & 6 & 8.33 & 1.40 & \textbf{1.11} & 10.06 & 1.61 & \textbf{1.39} \\
     & 8 & 4.39 & 0.79 & \textbf{0.59} & 5.45 & 0.93 & \textbf{0.77} \\
     & 10 & 2.05 & 0.42 & \textbf{0.33} & 2.67 & 0.51 & \textbf{0.42} \\
    \addlinespace
    web-Stanford & 6 & 9.82 & 2.49 & \textbf{1.91} & 14.76 & 5.95 & \textbf{5.52} \\
     & 8 & 5.13 & 1.24 & \textbf{0.96} & 7.76 & 3.06 & \textbf{2.78} \\
     & 10 & 2.07 & 0.54 & \textbf{0.46} & 3.10 & 1.51 & \textbf{1.50} \\
    \addlinespace
    web-NotreDame & 6 & 9.90 & 1.92 & \textbf{1.60} & 11.91 & 2.32 & \textbf{2.08} \\
     & 8 & 4.20 & 0.99 & \textbf{0.82} & 5.43 & 1.31 & \textbf{1.17} \\
     & 10 & 2.25 & 0.48 & \textbf{0.36} & 2.89 & 0.61 & \textbf{0.51} \\
    \bottomrule
  \end{tabular}
\end{table}

Table~\ref{tab:directed} gives errors for three web graphs from SNAP, with their links
kept one-way.
The correction cuts the error in harmonic centrality by a factor of 4.5 to 7.5, and in
total distance by 2 to 7.

\paragraph{The bias.}
On web-Google, 1024 runs at $p = 6$ without the last step were on average
\SI{0.131}{\percent} too high, over every node that the core reaches.
Subtracting~\eqref{eq:bias} left \SI{0.002}{\percent}, and brought the average error
from \SI{0.131}{\percent} down to \SI{0.021}{\percent}.

\paragraph{Common Crawl.}
Common Crawl publishes harmonic centralities for its graphs of the web, computed with
WebGraph's HyperBall.\footnote{\url{https://commoncrawl.org/web-graphs}. The release is
cc-main-2026-oct-nov-dec, at the level of domains.}
The latest has 126 million domains and 1.5 billion links.
Their script's setting is $p = 12$, which with our byte-sized registers would take
\SI{1}{\tera\byte}.
We averaged 256 runs at $p = 6$ on one NVIDIA L40S, using \SI{32}{\giga\byte} of its
memory.
That is four times as many registers in all.
Each run took about 6.5 seconds, and all of them, with the work between, 51 minutes.

We compared with exact searches for 195 domains that the core reaches.
The published values are too high by \SI{2.15}{\percent} on average, and by nearly as
much for every domain: the standard deviation is \SI{0.12}{\percent}.
That is the shared error of Section~\ref{sec:error}.
The same 256 runs without our correction are off by \SI{0.87}{\percent}, and with it by
\SI{0.053}{\percent}.
An earlier trial of 64 runs, as many registers as in the published run, was off by
\SI{0.36}{\percent}, before we subtracted the bias~\eqref{eq:bias}.
The order of the domains hardly differs, as an error that all share does not change it:
\SI{98}{\percent} of the published top \num{1000} are in ours.

\subsection{Speed}

We compare against the HyperBall in WebGraph 0.7~\cite{fontana2024webgraph},
written in Rust by a group that includes one of the method's authors, on the same
laptop's 20 threads.
We gave it every advantage we could: the graph as plain arrays in memory, its
fastest format; its byte-sized registers, which it joins with vector
instructions; the graph's transpose (here, the graph itself), so that it can skip
unchanged nodes; and a build for this processor.
Both versions compute total distances and harmonic centralities and run until no
counter changes.
Times are the best of two runs for WebGraph and three for ours, and include
filling the counters but not loading the graph; copying it to the GPU takes
0.1 to 0.3 seconds.
The two use different hashes, so the number of steps can differ slightly.

\begin{table}[t]
  \centering
  \caption{Time in seconds to estimate the centralities of every node.
  \emph{All} visits every node at every step; \emph{skip} leaves out what cannot
  have changed.
  $^{*}$One run, while other programs used about 3.5 of the 20 threads.}
  \label{tab:speed}
  \small
  \begin{tabular}{@{}lrrrrr@{}}
    \toprule
    & & WebGraph & \multicolumn{2}{c}{Ours (GPU)} & Times \\
    \cmidrule(lr){4-5}
    Graph & $p$ & (CPU) & All & Skip & faster \\
    \midrule
    web-Google & 6 & 0.45 & 0.10 & 0.08 & 5.5 \\
     & 8 & 1.42 & 0.15 & 0.09 & 16.4 \\
     & 10 & 4.71 & 0.51 & 0.31 & 15.1 \\
    \addlinespace
    cit-Patents & 6 & 2.82 & 0.39 & 0.30 & 9.4 \\
     & 8 & 6.64 & 0.60 & 0.39 & 17.0 \\
     & 10 & 24.06 & 2.06 & 1.21 & 19.9 \\
    \addlinespace
    wiki-topcats & 6 & 0.63 & 0.12 & 0.09 & 7.3 \\
     & 8 & 1.90 & 0.22 & 0.14 & 13.7 \\
     & 10 & 8.57 & 1.07 & 0.63 & 13.6 \\
    \addlinespace
    LiveJournal & 6 & 2.63 & 0.49 & 0.34 & 7.6 \\
     & 8 & 7.19 & 0.93 & 0.58 & 12.4 \\
     & 10 & 27.39 & 3.48 & 2.18 & 12.6 \\
    \addlinespace
    Orkut & 6 & 6.45 & 0.54 & 0.39 & 16.3 \\
     & 8 & 17.68 & 1.10 & 0.85 & 20.9 \\
     & 10 & 62.34 & 5.04 & 3.67 & 17.0 \\
    \addlinespace
    roadNet-CA & 6 & 12.03 & 3.36 & 2.72 & 4.4 \\
     & 8 & 40.36 & 6.37 & 5.15 & 7.8 \\
     & 10 & 196.21$^{*}$ & 17.94 & 11.88 & 16.5 \\
    \bottomrule
  \end{tabular}
\end{table}

At $p = 8$ and 10, the GPU is 12 to 21 times faster on the graphs with small
diameters (Table~\ref{tab:speed}).
At $p = 6$, where a counter is only 64 bytes and leaves three quarters of a warp
idle, it is 5 to 16 times faster.
Skipping what has not changed accounts for a factor of 1.3 to 1.7.
Without it, the GPU is still 4 to 16 times faster.

The road network is the hardest case.
It needs over 800 steps, each of which has little to do, since nodes have three
neighbours on average.
The GPU is 4 to 17 times faster.

\paragraph{For the same accuracy.}
Since corrected counters at $p = 6$ are more accurate than plain ones at $p = 10$
on the other five graphs, the two contributions multiply.
Our times at $p = 6$ are 57 to 158 times shorter than WebGraph's at $p = 10$.
Nothing in the correction needs a GPU, however, and most of that gain would be
open to a CPU implementation too: WebGraph itself takes 9 to 14 times less time
at $p = 6$ than at $p = 10$ on those graphs.

\paragraph{Is our plain HyperBall a fair baseline?}
Its errors could have been larger than those of HyperBall as others implement it.
We measured WebGraph's in the same way, on the same nodes.
At $p = 8$ its harmonic centralities were off by 4.8, 5.2 and
\SI{5.1}{\percent} on web-Google, wiki-topcats and cit-Patents, over 20 to 40
hashes; ours, over 100, were off by 5.1, 4.7 and \SI{3.9}{\percent}.
An error shared by all nodes with a standard deviation of
$1.04/\sqrt{256} = \SI{6.5}{\percent}$ has a mean size of
\SI{5.2}{\percent}.
(Version 0.7.1 of WebGraph hashes node numbers without a seed unless nodes have
weights, so repeating a run gives the same estimates.
We gave every node a weight of~1.)

\subsection{Counting from history}
\label{sec:history}

HyperBall estimates each ball from its counter alone.
Cohen~\cite{cohen2015ads} showed how to do better by using the counter's history
(historic inverse probability, or HIP; Ting~\cite{ting2014streamed} found the
same for streams).
Whenever an item changes the sketch, add one over the probability that a new item
would have.
The errors of these additions are uncorrelated, and the total has half the
variance.
Cohen suggested using this with HyperANF.
How does it compare with our correction, and can they be combined?

\paragraph{In batches.}
The method needs items one at a time, but HyperBall's counters only show what a
whole step has added.
We therefore estimate the size of each batch by maximum likelihood, from the
counter before and after.
For the idealised counter of Section~\ref{sec:error}, let a batch of $r$ items
take a ball from $b$ to $c = b + r$.
A register with value $y$ changes if the smallest of $r$ new values is below $y$,
and carries information $(1 - e^{-ry})/r^2$ about $r$.
Averaged over $y \sim \mathrm{Exp}(b)$, that is $1/(rc)$, so
\begin{equation}
  \Var(\est{r}) = \frac{c\,(c - b)}{m},
  \qquad\text{against}\quad \frac{c^2 - b^2}{m}
\end{equation}
for the difference of two ordinary counts.
When balls grow slowly that is half the variance, as for single items.
When each is many times the last there is nothing to gain, because a new batch
overwrites most registers and with them the history.
In simulation HyperLogLog behaves the same way, but its rounding of ranks costs the
history more: for slow growth it leaves 0.82 of the ordinary error, not
$1/\sqrt{2}$.

\paragraph{Together.}
Batches have uncorrelated errors, so the error of the running total is again a
random walk, with $\sum c_t(c_t - c_{t-1})$ for its clock.
It starts at the degree, which is exact, and the size of the component says where
it should end.
So it can be pinned as in Equation~\eqref{eq:bridge}, with this clock in place of
$\est{c}_t^{\,2}$.
To first order the result is the best that the counters allow: the likelihood of a
counter's whole path is the product of those of its batches, and pinning is what
imposing the known total on them amounts to.

\begin{table}[t]
  \centering
  \caption{Average relative error (\si{\percent}) in harmonic centrality at
  $p = 8$, for 100 random nodes.
  \emph{History} is Cohen's method in batches of a step, and \emph{+} adds our
  correction.
  On the right, full all-distances sketches with $k = 64$, simulated, and their
  mean size.}
  \label{tab:history}
  \small
  \begin{tabular}{@{}lrrrrrrr@{}}
    \toprule
    & \multicolumn{4}{c}{HyperBall, 256 bytes} & \multicolumn{3}{c}{All-distances sketch} \\
    \cmidrule(lr){2-5}\cmidrule(l){6-8}
    Graph & Plain & History & Ours & History + & History & History + & Bytes \\
    \midrule
    web-Google & 5.13 & 4.47 & 0.71 & 0.61 & 5.84 & 1.06 & \num{3351} \\
    cit-Patents & 3.74 & 3.48 & 0.49 & 0.40 & 7.91 & 0.64 & \num{3836} \\
    wiki-topcats & 5.24 & 4.77 & 0.60 & 0.56 & 5.94 & 0.84 & \num{3589} \\
    LiveJournal & 3.25 & 3.41 & 0.56 & 0.48 & 5.44 & 0.69 & \num{3902} \\
    Orkut & 3.79 & 3.79 & 0.61 & 0.54 & 6.71 & 0.83 & \num{3763} \\
    roadNet-CA & 3.42 & 3.42 & 1.47 & 1.23 & 3.83 & 2.07 & \num{3627} \\
    \bottomrule
  \end{tabular}
\end{table}

\paragraph{Results.}
Table~\ref{tab:history} compares them, over 8 to 60 hashes a graph.
History alone changes little: it reduces the noise in each step, but the shared
error is still there.
(That is one error a hash, so differences of a few percent between the first two
columns are noise.)
Our correction removes it, and is 2 to 8 times more accurate than history alone.
Together they are better than either, by a further 7 to \SI{18}{\percent} over the
correction.
Taking each neighbour's contribution as a batch of its own, which is possible when
neighbours are joined one after another, gains up to \SI{8}{\percent} more.

Our correction applies to Cohen's own sketches just as well.
Their errors are also a random walk with a known end, and pinning it cuts them by a
factor of 5 to 12 on the graphs with small diameters, and of 2 on the road network.
Even so, with 13 to 15 times the memory of our counters (at five bytes an entry),
they are 1.2 to 1.5 times less accurate.
That is the price of what they keep, which HyperBall throws away: a sample of nodes
and their distances, from which other measures can be estimated later.

We have not added history to the GPU implementation.
It needs an iterative estimate for every counter that changes, and gains much less
than the correction, which costs two sums.

\section{Related work}
\label{sec:related}

ANF~\cite{palmer2002anf} introduced the idea of passing small counters along edges
to estimate how many nodes are within each distance.
HyperANF~\cite{boldi2011hyperanf} replaced its counters with HyperLogLog, and
HyperBall~\cite{boldi2013hyperball} extended it from the whole graph to every
node.
The reference implementation is now part of the Rust version of
WebGraph~\cite{fontana2024webgraph}, which we compare against.

Cohen's all-distances sketches~\cite{cohen1997size,cohen2015ads} keep, for every
node, a sample of the others with their distances.
They are larger than HyperBall's counters, and can answer questions that are only
asked later.
Section~\ref{sec:history} compares their estimators with ours.

Two earlier estimators also use a known total.
Cohen and Kaplan~\cite{cohen2008tighter} estimate the weight of part of a set from
a sample of it, and do better when the weight of the whole is known, as the errors
of the parts must then cancel.
They count sketches of neighbourhoods in networks among the cases where it is not.
In an undirected graph it is, since the sizes of all components can be found in one
pass over the edges.
Closest to our correction is Cohen's \emph{permutation
estimator}~\cite{cohen2015ads}, which counts the nodes within each distance using
the number of nodes in the graph, and in her simulations beats HIP once a count
passes a fifth of it.
It needs an all-distances sketch whose ranks are a random permutation of the nodes,
and was evaluated only by experiment.
Ours works on HyperLogLog counters, uses each node's degree as well as the size of
its component, and comes with a model of the error that says how much it removes.

Other methods sample.
Searches from a random set of nodes estimate the closeness of all the
others~\cite{eppstein2004fast,cohen2014closeness}, and the random-radius ball
method~\cite{inariba2017random} estimates harmonic centrality without bias from
searches of random depth.
Its authors point out that HyperBall had no error bound.

On GPUs, work on distance-based centralities has concentrated on exact
betweenness~\cite{mclaughlin2014betweenness} and on running many searches at
once~\cite{liu2016ibfs}.
The closest to ours is DiFuseR~\cite{gokturk2024difuser}, which passes sketches
related to HyperLogLog along edges on several GPUs.
It does so to choose influential nodes under a model of diffusion, where the
sketches estimate how many nodes each would reach, and does not measure
distances.

\section{Conclusion}

HyperBall's error is not noise to be averaged away.
It is mostly one error, shared by every step and every node, and an undirected
graph gives away what it is at both ends.
So, very nearly, does a directed one like the web.
Removing it costs almost nothing, and helps other estimators as much.
With it, a sixteenth of the memory gives the same accuracy or better on the graphs
with small diameters that we tried, which matters most on a GPU, where memory is
what runs out first.

The same idea should apply wherever sketches of nested sets are compared and the
size of one is known.
Two things are left to do: estimating the error that remains for each node,
which the model also gives; and sending edges to the GPU in parts, for graphs that do
not fit.

\section*{Code and data availability}

The implementation, the experiments and their results are at
\url{https://github.com/stiege/hyperball-gpu}, under the MIT and Apache~2.0
licences.
So is a proof of Proposition~\ref{prop:cov} that has been checked by the Lean proof
assistant, for registers with finitely many values, and of HyperLogLog's registers being an
example.
It does not cover the step from scores to estimates, which is to first order, or
Proposition~\ref{prop:clock}.
The graphs are available from SNAP~\cite{snap}.

\bibliographystyle{unsrt}
\bibliography{references}

\appendix
\section{The clock for sets of any size}
\label{sec:clock}

Section~\ref{sec:error} treats the number of items in a set as Poisson, with mean $a$.
A real set has a fixed size, so what matters is the error against the number $N_A$ of
items actually counted.
Let $I_1(\rho)$ be the information in one register about the mean number $\rho$ of items
it sees, so that all $m$ together have $I(a) = I_1(a/m)/m$ about $a$.

\begin{proposition}
\label{prop:clock}
To first order the best estimates $\est{a}$ and $\est{b}$ for $A \subset B$ satisfy
\[
  \Cov(\est{a} - N_A,\, \est{b} - N_B) = \Var(\est{a} - N_A) = V(a),
  \qquad V(c) = \frac{m}{I_1(c/m)} - c .
\]
\end{proposition}

\begin{proof}
A list of the items is itself a counter for which counts add, with score
$(N_A - a)/a$, and the registers are a function of it.
As in Proposition~\ref{prop:cov}, the conditional mean of its score, given the registers
of $A$ or of $B$, is their score.
So $\Cov(\est{a}, N_A) = a$ and $\Cov(N_A, \est{b}) = a$.
The items of $B \setminus A$ are independent of $A$, so $\Cov(\est{a}, N_B)$ and
$\Cov(N_A, N_B)$ are $a$ too.
With $\Cov(\est{a}, \est{b}) = 1/I(a)$, the covariance is $1/I(a) - a - a + a$.
Taking $B = A$ gives the variance.
\end{proof}

For large sets $V(c)$ tends to $s^2 c^2$.
It is \SI{99}{\percent} of that at $c = 100m$, \SI{91}{\percent} at $10m$, and half at
$m/4$.
In simulations with 256 registers and sets of $m/4$ to $100m$ items, the variance of
the best estimate was within \SI{1}{\percent} of $V$.
The correction~\eqref{eq:bridge} keeps its form with $V(\est{c}_t)$ in place of
$\est{c}_t^{\,2}$.

\paragraph{Does it matter?}
Not for centralities.
We gave both clocks, and three ways of estimating counts, the same counters, for 200 nodes
of each graph in Table~\ref{tab:graphs}, at $p = 6$, 8 and 10, with 20 to 100 hashes.
The exact clock changed the mean errors by less than \SI{0.1}{\percent} of themselves,
because nearly all of each sum comes from balls much larger than $m$.
Maximum likelihood throughout, in place of HyperLogLog++'s switch between
estimates~\cite{heule2013hyperloglog}, lowered them on average by \SI{1.5}{\percent} for
harmonic centrality and \SI{2.0}{\percent} for total distance.
It needs an iterative solution for every count, so we do not use it.

\end{document}